\documentclass[11pt]{article}
\usepackage[T1]{fontenc}
\usepackage[utf8]{inputenc}
\usepackage{lmodern,microtype,booktabs,graphicx,amsmath,caption}
\usepackage[margin=1in]{geometry}
\usepackage[round]{natbib}
\usepackage[hidelinks]{hyperref}
\title{Does the Same Rating Curve Fit Guaranteed Bonds? Official Fair Yields and Bank Guarantees in Taiwan}
\author{Ming-Fong Sie\\ \small Master Program in Intelligent Computing and Big Data\\ \small Chung Yuan Christian University, Taoyuan, Taiwan}
\date{December 2026}
\hypersetup{pdftitle={Does the Same Rating Curve Fit Guaranteed Bonds? Official Fair Yields and Bank Guarantees in Taiwan},pdfauthor={Ming-Fong Sie}}
\begin{document}
\maketitle
\begin{abstract}
\noindent
Bonds guaranteed by a bank are usually rated through the guarantor, and the Taipei Exchange values them from the yield curve of that rating. We test whether this curve fits them, using 1,275 New Taiwan dollar bonds and official fair yields since 2022. At issuance, the coupons of senior guaranteed bonds are a median of 23.4 basis points above the official fair yield, against 2.3 for unsecured corporate bonds. With controls for timing and bond terms, the difference is 12.1 basis points. A simple add-on of 18.8 basis points, estimated from issues of 2022 to 2024, would have reduced the mean absolute error for guaranteed bonds from 19.7 to 6.4 basis points in 2025 and from 30.7 to 13.7 in 2026, although the deviation is not stable in every year. The cause remains open. Guaranteed bonds also pay about 10 to 12 basis points more than unsecured corporate bonds of the same rating, but their issuers are much smaller and mostly construction companies. With controls for issuer size, leverage and profitability, the differences are no longer significant. We therefore document a bias in valuation and do not attribute it to the guarantee itself.
\end{abstract}

\section{Introduction}

A credit rating is often used as a summary of a bond's price. Investors group bonds by rating, and the Taipei Exchange (TPEx) builds its daily fair prices for corporate bonds from rating curves \citep{tpex2022}. For a bond guaranteed by a bank, the rating usually belongs to the bank. If the bond has no rating of its own, the TPEx uses the rating of the guarantor, and the issuer itself is usually unrated.

The TPEx publishes a fair yield for most bonds every day, so this rule can be tested directly. If the rating of the guarantor were sufficient to value a guaranteed bond, new issues would carry coupons close to the first published fair yield. For unsecured corporate bonds this holds: the median coupon is 2.3 basis points (bp) above the fair yield. For senior guaranteed bonds it is 23.4~bp above. Part of this raw difference reflects when and at what tenor the bonds were issued; with controls, the difference between the two types is 12.1~bp. It is not driven by a few large issuers: without the five largest unsecured issuers, the median for unsecured bonds is 1.5~bp and the difference with controls is 10.5~bp. This is our main result. It matters because official yields can be used to value portfolios.

A simple add-on would have reduced the errors in 2025 and 2026, although the deviation is not stable in every year. We take the median deviation of guaranteed bonds issued in 2022 to 2024, 18.8~bp, and add it to the fair yields of later issues. The mean absolute error for guaranteed bonds falls from 19.7 to 6.4~bp in 2025 and from 30.7 to 13.7~bp in 2026. In 2023, however, the median deviation was only 5.4~bp, for seven bonds, and an add-on based on earlier issues would have increased the error.

We then ask what lies behind the difference, with two comparisons that need no yield curve. First, senior guaranteed bonds pay a median of 11.3~bp more than matched unsecured corporate bonds with the same rating and a similar tenor and issue date. Regressions give 10 to 12~bp. Second, they pay about 20~bp more than the senior debentures of their own guarantor, although the holder has a claim on the same bank and an additional claim on the issuer. The second gap cannot be read as an effect of the guarantee alone. Unsecured corporate bonds also pay 7 to 11~bp more than bank debentures of the same rating. A third to a half of the gap to debentures is thus common to corporate bonds.

The issuers differ as well. Of the 136 senior guaranteed bonds, 94 are issued by construction companies, while no unsecured bond is. The median guaranteed bond comes from a company with assets of NT\$26 billion, the median unsecured bond with such data from one with NT\$674 billion. In the subsample with annual accounts, controls for the size, leverage and profitability of the issuer reduce the difference from the fair yield from 8.5 to 4.4~bp and the gap to unsecured corporate bonds from 8.3 to 6.5~bp. Neither is then significant at the 5 percent level. We therefore show that the official curve does not fit guaranteed bonds at issuance, but we cannot say how much of this is due to the guarantee and how much to the issuers that use it.

One feature of the data matters for this comparison. The open issuance file has a single code for guarantee and seniority, so a bond that is both guaranteed and subordinated looks like any other guaranteed bond. We identify 26 such bonds, mostly of life insurers, and report them separately. Treating them as ordinary guaranteed bonds would more than triple the regression estimate.

Terms, coupons and current ratings come from issuance data released under an open government license. Public issue documents and, for a few bonds, news reports are used only to establish seniority. The data and code for the comparisons between bonds are public. Only two parts use other sources, which we do not redistribute: the comparison with fair yields uses the daily files on the TPEx website, and the issuer controls use annual accounts from the Market Observation Post System.

\paragraph{Related work.}
Credit ratings and expected default explain only part of corporate yield spreads \citep{elton2001,collin2001}, and liquidity accounts for a further part \citep{chen2007}. Closest to our result, \citet{john2003} show that secured public debt can carry higher yields than unsecured debt once the credit rating is controlled for, which they explain with agency problems and an imperfect rating process. In the U.S. municipal market, insured bonds traded at higher yields than uninsured bonds of the same rating during the 2007--2009 crisis \citep{bergstresser2010}, and \citet{cornaggia2024} find that insurance added little value beyond ratings after 2008. For Japan, \citet{han2019} compare bank-guaranteed bonds with rated bonds and report that the effect of bank guarantees on yield spreads becomes much weaker after the global financial crisis, as issuers rely more on ratings. That guaranteed bonds pay more has a precedent in China: \citet{huang2020} study non-financial bonds from 2007 to 2015 and compare bonds with the same issue rating. Bonds whose rating was raised by a guarantee carry a higher risk premium than unsecured bonds with that rating, especially if the guarantor is a local state-owned enterprise or a specialized guarantee company. The opposite holds for bonds in the top category that are guaranteed by central state-owned enterprises. That a guaranteed bond can pay more than its rating suggests is thus known. We add three things. We test an official valuation rule against its own published yields, and test a simple correction on later issues. The guarantors here are banks, which issue debt themselves, so we can compare a guaranteed bond with the debt of its own guarantor. And we show how a missing seniority field in open data can distort such estimates. 
For Taiwan, two master's theses study earlier issues. \citet{pan2004} finds that the spreads of guaranteed bonds are not significantly related to ratings, while those of unsecured bonds are. \citet{liang2006} reports that negative credit spreads are concentrated in guaranteed bonds. Both point to demand from bond funds as a likely reason; \citet{pan2004} suggests that these funds preferred bonds backed by both an issuer and a bank. Guaranteed bonds thus seem to have been expensive then, while we find that they pay more than their rating implies today. We return to this change in Section~\ref{sec:interpretation}.

\section{Data}\label{sec:data}

\paragraph{Source.}
Issue terms come from the TPEx issuance files for corporate bonds and bank debentures, published on Taiwan's open data platform (data sets 11405 and 11404) under the Open Government Data License. We use the files dated 29 December 2026. They give the issue and maturity dates, coupon rate, issue size, repayment type, a code for guarantee and seniority, and the current ratings of the bond, the issuer and the guarantor.

\paragraph{Rating.}
We assign each bond a national-scale rating with the published TPEx rule \citep{tpex2022}. The bond's own rating is used when there is one. Otherwise we use the guarantor's rating for guaranteed bonds and the issuer's rating for unsecured bonds, lowered by one notch if the bond is subordinated. Ratings of Taiwan Ratings and national-scale ratings of Fitch are placed on one scale, from twAAA to twBBB.

\paragraph{Seniority.}
The file codes a bond as guaranteed, unsecured or subordinated, but not as both guaranteed and subordinated. We checked all 162 guaranteed bonds by the title of the issue, using the lists of issue terms published by the Taiwan Depository \& Clearing Corporation and, for five bonds that are not in these lists, issuer documents and news reports. We find 26 subordinated bonds: 16 of two life insurers, five of a securities firm and five of three futures firms. The other 136 are titled as ordinary guaranteed bonds, and we call them senior. The TPEx valuation rules treat senior and subordinated guaranteed bonds separately, so the exchange makes this distinction; it is only missing in the open files. We applied the same check to the bonds coded as unsecured. Nine of them (five corporate bonds and four bank debentures) are titled as subordinated, and we reclassify them; 24 corporate bonds and six debentures are not in the lists and keep their code. The results of the check and their sources are published with the code. None of the 136 senior bonds has its own rating, and the issuer is rated for only three, so their assigned ratings are those of the guarantors.

\paragraph{Sample.}
The files contain 1,497 distinct bonds. We keep bonds with a maturity date (1,354), a fixed positive coupon in New Taiwan dollars (1,322) and an issue date up to the file date (1,316). We drop four bonds with a repayment date before maturity that are not amortizing, and 37 bonds without a known guarantee type, issue size or rating of at least twBBB. The final sample has 1,275 bonds from 166 issuers, issued from July 2013 to December 2026.

Table~\ref{tab:desc} describes the sample. Senior guaranteed issues are small, with a median size of NT\$0.8 billion against NT\$3.1 billion for unsecured bonds. Coupons in the table are not comparable across rows, because issue dates and tenors differ. Subordinated bonds, guaranteed or not, are not used below unless stated. The comparisons with corporate bonds use the 742 unsecured corporate bonds and the 136 senior guaranteed bonds, 878 in total. The 143 senior bank debentures serve only as a separate control group.

\paragraph{Fair yields.}
The TPEx publishes a fair price and yield for eligible bonds every trading day. We use the 1,207 daily files from 3 January 2022, when the exchange began to compute them itself, to 24 December 2026. They cover 118 of the 131 senior guaranteed bonds issued in this period, almost always from the issue date. The other 13 bonds come from five construction companies, eight of them from one company. Each names a single guaranteeing bank, so joint guarantees are not the reason, and we do not know why they have no fair yield near issuance. Their coupons are not unusual: relative to corporate bonds they are 3.4~bp (2.5) higher than those of the other guaranteed bonds. Each file also names the rating curve used for the bond, which gives the rating at issuance.

\paragraph{Guarantor.}
The guarantee description names the guaranteeing bank for 135 of the 136 bonds. For 127 bonds the bank also has fixed-rate senior debentures in the sample. We assigned the names by hand-checked rules, and the rating of the guarantor agrees with the rating of the debenture issuer in all 127 cases.

\paragraph{Construction companies.}
We mark the 26 issuers of guaranteed bonds that belong to the category building materials and construction in the official industry classification of the Taiwan Stock Exchange and the TPEx. The list is published with the code. No issuer of unsecured corporate bonds in the sample is in this category; the engineering contractor CTCI and the real estate broker Sinyi are classified as ``other''.

\paragraph{Issuer accounts.}
Total assets, liabilities and pre-tax profit come from the Market Observation Post System, which publishes the annual accounts of companies listed on the Taiwan Stock Exchange or the TPEx. We use the tables for companies outside the financial sector for 2020 to 2025 and give each bond the accounts of the year before issuance. They cover all 136 senior guaranteed bonds, but only 303 of the 742 unsecured corporate bonds. The others were issued before 2021, or their issuers are financial companies or are not listed.

\begin{table}[t]
\centering
\caption{Sample by type and rating category}\label{tab:desc}
\small
\begin{tabular}{llrrrrrr}
\toprule
& & & & Coupon & Tenor & Size & Issue\\
Type & Rating & Bonds & Issuers & (\%) & (years) & (NT\$bn) & year\\
\midrule
Unsecured corporate & All & 742 & 63 & 1.74 & 7 & 3.4 & 2023 \\
 & twAAA & 357 & 6 & 1.70 & 7 & 4.1 & 2023 \\
 & twAA & 254 & 31 & 1.70 & 7 & 3.4 & 2024 \\
 & twA & 129 & 25 & 1.90 & 5 & 2.1 & 2024 \\
 & twBBB & 2 & 1 & 0.75 & 7 & 1.1 & 2021 \\
\addlinespace
Senior bank debentures & All & 143 & 23 & 1.70 & 5 & 2.0 & 2025 \\
 & twAAA & 48 & 7 & 1.70 & 5 & 2.8 & 2025 \\
 & twAA & 91 & 14 & 1.68 & 5 & 1.5 & 2024 \\
 & twA & 4 & 2 & 1.98 & 5 & 3.0 & 2024 \\
\addlinespace
Bank-guaranteed & All & 136 & 49 & 1.96 & 5 & 0.8 & 2024 \\
 & twAAA & 61 & 33 & 1.92 & 5 & 0.7 & 2024 \\
 & twAA & 65 & 33 & 1.96 & 5 & 1.0 & 2025 \\
 & twA & 10 & 7 & 2.08 & 3 & 0.7 & 2025 \\
\addlinespace
Subordinated & All & 228 & 49 & 2.38 & 10 & 2.9 & 2023 \\
 & twAA & 119 & 21 & 3.70 & 10 & 4.7 & 2024 \\
 & twA & 91 & 26 & 1.95 & 10 & 2.0 & 2021 \\
 & twBBB & 18 & 4 & 2.55 & 7 & 0.8 & 2024 \\
\addlinespace
Guaranteed, subordinated & All & 26 & 6 & 3.50 & 10 & 1.0 & 2025 \\
 & twAA & 12 & 6 & 3.24 & 6 & 1.5 & 2026 \\
 & twA & 14 & 3 & 3.75 & 10 & 1.0 & 2024 \\
\bottomrule
\end{tabular}
\begin{minipage}{0.88\linewidth}\vspace{4pt}\footnotesize Coupon, tenor, size and issue year are medians. An issuer can appear in more than one row.\end{minipage}
\end{table}

\section{Comparison with official fair yields}\label{sec:fair}

The TPEx values a guaranteed bond without its own rating from the curve of the guarantor's rating. If this were how the primary market prices such bonds, their coupons would be close to the first published fair yield. Table~\ref{tab:fair} shows that they are not.

\begin{table}[t]
\centering
\caption{Coupons, official fair yields and ratings at issuance (bp)}\label{tab:fair}
\small
\setlength{\tabcolsep}{5pt}
\begin{tabular}{lrrrcrr}
\toprule
& Bonds & Issuers & Median & 95\% interval & Mean & Positive\\
\midrule
\multicolumn{7}{l}{\emph{Panel A. Coupon minus the fair yield at issuance}}\\
Senior guaranteed bonds & 118 & 45 & 23.4 & [19.1, 26.5] & 21.4 & 89\% \\
Unsecured corporate bonds & 539 & 53 & 2.3 & [1.0, 4.3] & 4.4 & 64\% \\
\quad without the five largest issuers & 248 & 48 & 1.5 & [$-$0.8, 5.3] & 4.7 & 57\% \\
Senior bank debentures & 102 & 21 & $-$1.8 & [$-$5.0, $-$0.1] & $-$1.8 & 37\% \\
Guaranteed subordinated bonds & 9 & 4 & 104.3 & [41.5, 133.6] & 106.2 & 100\% \\
\addlinespace
\multicolumn{7}{l}{\emph{Panel B. Coupon minus matched unsecured corporate bonds, rating at issuance}}\\
Within 30 days & 83 & 35 & 12.0 & [8.0, 16.7] & 13.2 & 86\% \\
Within 90 days & 103 & 39 & 15.0 & [8.5, 19.0] & 13.9 & 81\% \\
\bottomrule
\end{tabular}
\begin{minipage}{0.96\linewidth}\vspace{4pt}\footnotesize Bonds issued since January 2022. The fair yield is the first one published within 14 days of issuance. Panel B matches as in Section~\ref{sec:same}, with the rating curve that the TPEx used for the bond on that day. Intervals resample issuers.\end{minipage}
\end{table}

The coupons of senior guaranteed bonds are a median of 23.4~bp above the fair yield, and 89 percent are above it. For unsecured corporate bonds the median is 2.3~bp, and for senior bank debentures it is $-$1.8~bp. The curve thus fits unsecured bonds and debentures at issuance, and misses guaranteed bonds. Coupons are fixed before the issue date, so yields may have moved in between. A regression of the difference on an indicator for guaranteed bonds with month effects removes common movements and gives 14.5~bp (standard error 1.9), or 12.1 (2.2) with effects for rating curve and tenor and controls for size and repayment type. The full deviation of guaranteed bonds is thus about 23~bp, and 12.1~bp is our measure of how much more the curve misses them than unsecured bonds issued under similar conditions. This difference is 14.4~bp (2.2) for construction companies and 7.4 (2.6) for other issuers. The largest unsecured issuers do not drive the result. Taipower, Hon Hai, TSMC, CPC and Far Eastern New Century account for 291 of the 539 unsecured bonds. Without them, the median difference of unsecured bonds is 1.5~bp and the regression gives 10.5~bp (3.2). For single bonds the curve is less exact than the median suggests: the median absolute difference is 6.2~bp for unsecured bonds, or 7.6 without the five issuers, but 23.7 for guaranteed bonds.

These numbers describe how far the curve misses, not why. In the subsample with annual accounts, controls for the size, leverage and profitability of the issuer reduce the difference from 8.5~bp (2.7) to 4.4 (3.8), which is not significant (Section~\ref{sec:issuer}). The following sections look at possible reasons.

\paragraph{Would an add-on help?}
A systematic deviation can be corrected if it is stable enough. Table~\ref{tab:oos}, Panel~A, shows the deviation by year of issue. The median for guaranteed bonds is positive in every year and above that of unsecured bonds, but it varies between 5.4~bp in 2023, with only seven bonds, and 30.2~bp in 2026. The deviations are widely spread in 2022.

We use only the 59 guaranteed bonds issued in 2022 to 2024 to set an add-on, their median deviation of 18.8~bp, and apply it to the fair yields of the 59 bonds issued in 2025 and 2026 (Panel~B). The mean absolute error falls by 13.2~bp in 2025 and by 17.0~bp in 2026, and both intervals exclude zero. The same add-on does not improve the values of unsecured bonds: their error increases in 2025, and the interval for 2026 includes zero. This is expected, because their deviation is small to begin with. It only shows that the correction should not be applied to all corporate bonds.

\begin{table}[t]
\centering
\caption{Deviation by year, and a fixed add-on applied to later issues (bp)}\label{tab:oos}
\small
\setlength{\tabcolsep}{5pt}
\begin{tabular}{lrrrcrrrc}
\multicolumn{9}{l}{\emph{Panel A. Deviation by year of issue}}\\[2pt]
\toprule
& \multicolumn{4}{c}{Senior guaranteed} & \multicolumn{4}{c}{Unsecured corporate}\\
\cmidrule(lr){2-5}\cmidrule(lr){6-9}
& Bonds & Issuers & Median & Middle half & Bonds & Issuers & Median & Middle half\\
\midrule
2022 & 27 & 18 & 26.2 & [$-$1.7, 39.4] & 80 & 20 & 8.8 & [$-$6.1, 22.1] \\
2023 & 7 & 6 & 5.4 & [1.4, 11.5] & 110 & 31 & 0.0 & [$-$4.2, 3.0] \\
2024 & 25 & 17 & 19.1 & [16.2, 28.4] & 104 & 25 & 1.7 & [$-$3.5, 7.0] \\
2025 & 30 & 16 & 22.4 & [14.5, 25.1] & 145 & 36 & 2.5 & [$-$1.5, 8.7] \\
2026 & 29 & 20 & 30.2 & [22.3, 42.0] & 100 & 30 & 6.3 & [0.8, 15.7] \\
\bottomrule
\end{tabular}

\vspace{8pt}
\begin{tabular}{lrrrrrcr}
\multicolumn{8}{l}{\emph{Panel B. Add-on estimated from issues of 2022 to 2024}}\\[2pt]
\toprule
& & & \multicolumn{2}{c}{Mean absolute error} & & & Median\\
\cmidrule(lr){4-5}
& Bonds & Issuers & Official & Add-on & Change & 95\% interval & left\\
\midrule
Guaranteed, 2025 & 30 & 16 & 19.7 & 6.4 & $-$13.2 & [$-$17.6, $-$7.9] & 3.6 \\
Guaranteed, 2026 & 29 & 20 & 30.7 & 13.7 & $-$17.0 & [$-$18.8, $-$14.2] & 11.4 \\
Unsecured, 2025 & 145 & 36 & 7.6 & 16.1 & 8.6 & [4.5, 11.9] & $-$16.3 \\
Unsecured, 2026 & 100 & 30 & 10.7 & 13.1 & 2.4 & [$-$3.9, 6.8] & $-$12.5 \\
\bottomrule
\end{tabular}
\begin{minipage}{0.98\linewidth}\vspace{4pt}\footnotesize The deviation, or error, is the coupon minus the official fair yield at issuance. ``Middle half'' gives the first and third quartiles. Panel~B compares the mean absolute error without and with an add-on of 18.8~bp, the median deviation of guaranteed bonds issued in 2022 to 2024. ``Median left'' is the median error after the add-on. Intervals resample issuers and take the add-on as given.\end{minipage}
\end{table}

A fixed add-on has limits. The deviation was larger in 2026, so 11.4~bp remain at the median. An add-on that is updated every month from all earlier issues leaves a mean absolute error of 11.5~bp in 2026. It would have failed in 2023, when only seven bonds were issued and the deviation was small: the error would have risen from 7.1 to 16.1~bp. We had also seen the later issues before we designed this test, although the add-on does not use them.

\paragraph{Trading.}
Evidence from trading is limited, and more files would not help: we use the daily files of the TPEx on outright trades for the whole period from January 2022 to December 2026. The senior guaranteed bonds in our sample appear in them with 45 daily observations that have a recent fair yield, and most of these fall in the first weeks after issuance, when bonds are placed. Only 10 observations, in eight bonds, are 30 days or more after issuance. Matured bonds also traded, but the open files no longer show whether they were guaranteed. The yields of the 10 observations are a median of 22.3~bp above the fair yield of the previous trading day, with an interval of 1.1 to 28.3. This suggests that the gap does not disappear after issuance, but eight bonds are too few for a firm conclusion. Our evidence on the fair yields thus concerns the time of issuance.

\section{Guaranteed and unsecured bonds with the same rating}\label{sec:same}

\subsection{Matched comparisons}
We match each senior guaranteed bond to all unsecured corporate bonds of other issuers with the same rating notch, a tenor within half a year and an issue date within a fixed window. The gap is the coupon of the guaranteed bond minus the average coupon of its matches. In the baseline window of 30 days, matched tenors are in practice equal, the median number of matches is three, and guaranteed bonds were issued on average less than one day earlier than their matches. Confidence intervals for the median resample issuers of guaranteed bonds. The $p$-values are from Wilcoxon signed-rank tests on issuer averages.

\begin{table}[t]
\centering
\caption{Coupon of guaranteed bonds minus matched bonds with the same rating (bp)}\label{tab:match}
\small
\setlength{\tabcolsep}{4pt}
\begin{tabular}{lrrrcrrr}
\toprule
Matching rule & Bonds & Issuers & Median & 95\% interval & Mean & Positive & $p$\\
\midrule
Within 30 days (baseline) & 76 & 34 & 11.3 & [7.3, 16.3] & 12.5 & 86\% & $<$0.001 \\
Within 7 days & 39 & 27 & 10.0 & [6.0, 15.0] & 10.8 & 82\% & 0.002 \\
Within 90 days & 93 & 37 & 12.0 & [7.0, 18.6] & 13.3 & 78\% & 0.001 \\
Similar size and same repayment & 9 & 6 & 5.0 & [$-$1.0, 9.0] & 4.8 & 67\% & 0.156 \\
\quad within 90 days & 20 & 12 & 10.3 & [3.2, 18.5] & 7.4 & 75\% & 0.021 \\
Excluding five largest unsecured issuers & 21 & 16 & 5.0 & [3.0, 16.0] & 10.2 & 90\% & 0.003 \\
\quad within 90 days  & 47 & 26 & 16.0 & [5.0, 23.0] & 18.8 & 85\% & $<$0.001 \\
Guarantee text names interest & 37 & 17 & 13.0 & [8.0, 21.3] & 14.8 & 92\% & $<$0.001 \\
Issued in 2026 & 15 & 10 & 20.0 & [9.5, 26.2] & 20.0 & 93\% & 0.006 \\
Issued before 2026 & 61 & 31 & 9.0 & [5.0, 13.6] & 10.7 & 84\% & $<$0.001 \\
Controls: senior bank debentures & 58 & 32 & 25.5 & [20.0, 30.0] & 23.2 & 93\% & $<$0.001 \\
\bottomrule
\end{tabular}
\begin{minipage}{0.96\linewidth}\vspace{4pt}\footnotesize All rules require the same notch and a tenor within half a year. The window is 30 days unless stated. ``Similar size'' means within a factor of two. The five largest unsecured issuers, by number of bonds, are Taipower, Hon Hai, TSMC, CPC and Far Eastern New Century. Controls are unsecured corporate bonds except in the last row.\end{minipage}
\end{table}

\begin{figure}[t]
\centering
\includegraphics[width=\linewidth]{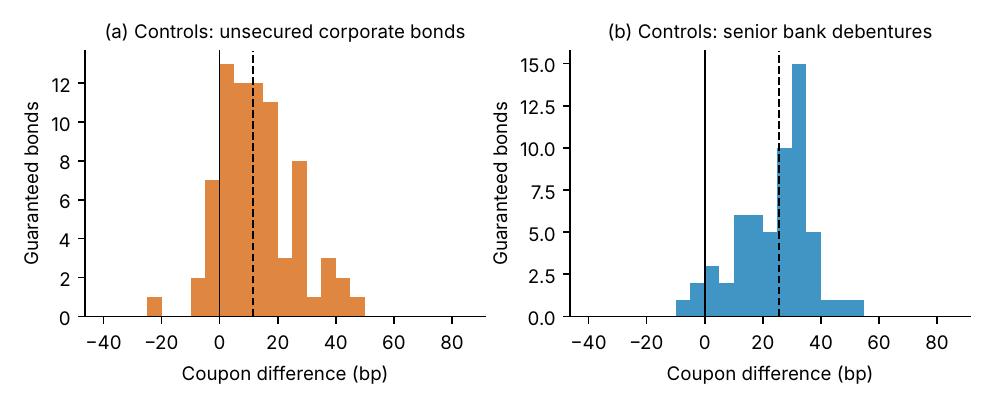}
\caption{Coupon of each guaranteed bond minus the average of its matches (same notch, tenor within half a year, issued within 30 days). The dashed line is the median.}\label{fig:gap}
\end{figure}

The median gap is positive in every version (Table~\ref{tab:match}, Figure~\ref{fig:gap}). It is 10.0~bp when issue dates are within seven days, so changes in market yields between issue dates do not explain it. The gap is widest, at 25.5~bp, when the controls are senior bank debentures, which are the closest available proxy for the debt of a guarantor. The baseline finds a match for 76 of the 136 guaranteed bonds, so the estimates do not cover every guaranteed bond.

Without the five largest unsecured issuers as controls, the median falls to 5.0~bp. This mainly reflects which bonds can still be matched: only 21 of the 76 remain, and the same 21 bonds have a median gap of 4.0~bp when all controls are used. With a 90-day window, 47 bonds remain without the five issuers and the median is 16.0~bp, with an interval of 5.0 to 23.0. The regression without them gives 11.1~bp (Table~\ref{tab:reg}, column 5). The result therefore does not depend on the large issuers, but the size of the gap differs considerably across bonds.

The weakest result is for matches of similar size and the same repayment type within 30 days. The median is 5.0~bp, the interval includes zero, and only nine bonds remain. With a 90-day window there are 20 such bonds, and the median is 10.3~bp with an interval of 3.2 to 18.5.

The 2026 row addresses the timing of ratings. For these bonds the rating is observed at most one year after issuance. The gap is 20.0~bp, larger than the 9.0~bp for earlier issues, which does not suggest that outdated ratings create the result. The subsample has only 15 bonds.

If all bonds are treated as the file codes them, the median is 12.5~bp for 84 bonds. The median is little affected, but the mean rises from 12.5 to 20.9~bp.

\subsection{Regressions}
Matching discards bonds without close matches. As a check we regress the coupon on an indicator for guaranteed bonds, using all unsecured and guaranteed corporate bonds, with fixed effects for the rating notch, the tenor in years and the issue month. Standard errors are clustered by issuer.

\begin{table}[t]
\centering
\caption{Regressions of the coupon (bp), corporate bonds that are not subordinated}\label{tab:reg}
\small
\begin{tabular}{lrrrrr}
\toprule
& (1) & (2) & (3) & (4) & (5)\\
\midrule
Bank-guaranteed & 11.3 & 10.3 & 10.7 & 12.2 & 11.1 \\
 & (1.9) & (2.5) & (2.8) & (2.6) & (2.8) \\
Amortizing &  & $-$1.9 & $-$0.8 & $-$1.0 & 1.1 \\
 &  & (1.9) & (1.9) & (2.5) & (1.3) \\
Log issue size &  & $-$0.6 & $-$0.9 & $-$2.6 & $-$0.4 \\
 &  & (0.7) & (0.7) & (0.9) & (0.7) \\
\midrule
Bonds & 878 & 878 & 878 & 344 & 496 \\
Issuers & 111 & 111 & 111 & 92 & 106 \\
Adjusted $R^2$ & 0.97 & 0.97 & 0.98 & 0.97 & 0.98 \\
\bottomrule
\end{tabular}
\begin{minipage}{0.88\linewidth}\vspace{4pt}\footnotesize Ordinary least squares with effects for rating notch, tenor in years and issue month. Column (3) uses effects for tenor by month and rating by quarter instead. Column (4) keeps bonds of at most NT\$2 billion. Column (5) excludes the five largest unsecured issuers. Standard errors clustered by issuer in parentheses.\end{minipage}
\end{table}

The estimate is 10 to 12~bp (Table~\ref{tab:reg}), close to the matched median. It does not change when the term structure may differ in every month and rating effects in every quarter (column 3), when only smaller bonds are used (column 4), or when the five largest unsecured issuers are excluded (column 5). Among the smaller bonds, larger issues pay less, so size matters there, but it does not account for the gap. With the seniority coding of the file, the estimate in column (2) would be 39.1~bp (standard error 14.8): the subordinated bonds of life insurers carry coupons of 3.5 to 3.8 percent, far above senior bonds of the time.

The gap is not uniform. In the specification of column (2) it is 12.1~bp (standard error 3.6) for guarantors rated in the twAAA category, 10.3 (2.5) for twAA and 1.9 (3.0) for twA, where there are only 10 guaranteed bonds. By issue year it is 0.7 (2.9) in 2021 with five bonds, between 4.5 and 10.6 in 2022 to 2025, and 19.1 (3.6) in 2026.

The increase in 2026 is not specific to guaranteed bonds. We add the senior bank debentures to the sample and keep issues since 2022. Relative to corporate bonds of the same rating, the coupons of guaranteed bonds rise by 9.3~bp (3.2) in 2026, and those of bank debentures by 8.3 (3.5), with 31 bonds each. The gap between guaranteed bonds and the debentures of their own guarantor hardly changes ($-$1.8~bp, 4.0). In 2026, bonds that depend on the credit of a bank thus became cheaper relative to corporate bonds in general. The data do not show why.

The daily fair-price files address the main weakness of the open data, which contain only current ratings. The rating curve at issuance equals our current rating for 112 of the 118 guaranteed bonds, but only for 419 of 539 unsecured bonds. With the ratings at issuance, the matched gap is 12.0~bp for 83 bonds (Table~\ref{tab:fair}, Panel B). The sample differs from the 76 bonds in Table~\ref{tab:match}: 61 bonds are in both, 15 drop out because they have no fair yield near issuance (7) or no longer have a match (8), and 22 find a match once unsecured bonds carry their rating at issuance. The regression corresponding to column (2) of Table~\ref{tab:reg} gives 12.9~bp (2.3). Outdated ratings do not create the result.

\section{Guaranteed bonds and the guarantor's own debt}\label{sec:bank}

We now match each guaranteed bond to the fixed-rate senior debentures of its own guarantor, with a tenor within half a year. Banks issue few such debentures in this data, so the windows are wider and most bonds have a single match.

\begin{table}[t]
\centering
\caption{Coupon of guaranteed bonds minus senior debentures of the same guarantor (bp)}\label{tab:bank}
\small
\begin{tabular}{lrrrrcrr}
\toprule
Issue dates & Bonds & Issuers & Banks & Median & 95\% interval & Mean & Positive\\
\midrule
Within 30 days & 8 & 8 & 5 & 26.0 & [19.0, 45.0] & 28.7 & 100\% \\
Within 90 days & 22 & 20 & 9 & 28.0 & [20.0, 45.0] & 34.4 & 95\% \\
Within 180 days & 45 & 30 & 13 & 26.0 & [20.0, 38.0] & 33.2 & 87\% \\
\bottomrule
\end{tabular}
\begin{minipage}{0.88\linewidth}\vspace{4pt}\footnotesize Tenor within half a year. Intervals resample issuers of guaranteed bonds. The windows are nested.\end{minipage}
\end{table}

The guaranteed bond pays more in almost all cases, with a median of 26 to 28~bp (Table~\ref{tab:bank}). Market yields can move within these windows. We therefore also regress the coupon on an indicator for guaranteed bonds in a pooled sample of the 127 guaranteed bonds and the 70 senior debentures of their guarantors, with effects for the bank, the tenor and the issue month. The estimate is 21.6~bp (standard error 2.9), or 20.3 (2.7) with controls for size and repayment type. We regard this as the better estimate, because it separates the gap from changes in market yields. Clustering by the 15 guaranteeing banks instead of issuers raises the standard error to 3.9.

\paragraph{How much is specific to guaranteed bonds?}
This gap compares a corporate bond with a bank bond, and the two classes may be priced differently even without a guarantee. We therefore estimate all three classes in one regression, with effects for rating, tenor and month (Table~\ref{tab:class}). Unsecured corporate bonds pay 7.3~bp (2.2) more than senior debentures of the same rating, or 11.3 (2.2) if only debentures of the guaranteeing banks are used. A third to a half of the gap between guaranteed bonds and debentures is thus found in unsecured corporate bonds as well. The rest, 11 to 14~bp, is the gap between guaranteed and unsecured corporate bonds. The differences from the fair yield give the same picture: with the same effects and controls, debentures are 6.9~bp (2.0) below unsecured corporate bonds, and guaranteed bonds 14.6 (2.3) above them. The second number differs from the 12.1~bp in Section~\ref{sec:fair} because the debentures now also enter the estimation of the common effects.

\begin{table}[t]
\centering
\caption{Three classes of bonds in one regression (bp)}\label{tab:class}
\small
\begin{tabular}{lrrrrr}
\toprule
& Guaranteed & Guaranteed & Unsecured & \multicolumn{2}{c}{Bonds}\\
\cmidrule(l){5-6}
& $-$ debentures & $-$ unsecured & $-$ debentures & Debentures & All\\
\midrule
All debentures & 20.0 (1.9) & 12.6 (2.4) & 7.3 (2.2) & 143 & 1021 \\
Debentures of guaranteeing banks & 22.7 (1.8) & 11.4 (2.4) & 11.3 (2.2) & 70 & 948 \\
All debentures, issues since 2022 & 21.9 (1.9) & 13.9 (2.4) & 8.0 (2.1) & 111 & 789 \\
\bottomrule
\end{tabular}
\begin{minipage}{0.96\linewidth}\vspace{4pt}\footnotesize Senior guaranteed bonds, unsecured corporate bonds and senior bank debentures. Effects for rating notch, tenor in years and issue month; controls for size and repayment type. The first column is the sum of the other two, up to rounding. Standard errors clustered by issuer in parentheses.\end{minipage}
\end{table}

Bank debentures and corporate bonds are not fully comparable, because investors face different rules for them. Insurers may hold bank debentures up to 35 percent of their funds in total, together with other bank instruments. For corporate bonds, guaranteed or not, they are limited to 5 percent of their funds and 10 percent of the equity of the issuer, for each company \citep{insuranceact}. The second limit is less strict than it may seem. For the median guaranteed bond, 10 percent of the issuer's equity is NT\$0.8 billion, 1.2 times the size of the bond, and it is below half the size for only 20 of the 136 bonds. A single insurer could thus buy a whole issue in more than half of the cases. For the median issuer, the limit equals about one third of its outstanding senior guaranteed bonds. For banks the rules favor neither: if a guarantee meets the requirements for credit risk mitigation, the guaranteed part of an exposure takes the risk weight of the guarantor \citep{fsc2023}.

\paragraph{Same issuer, different guarantors.}
Some issues are split into tranches with different guaranteeing banks. Only 10 pairs share the issuer, issue date, tenor and repayment type and differ in the assigned rating. The coupons are identical in seven pairs; in the other three the tranche with the weaker guarantor pays 1, 1 and 5~bp more. Tranches of one issue are usually priced together, so this is a descriptive observation and not a test.

\section{Construction companies and underwriters}\label{sec:sector}

\begin{table}[t]
\centering
\caption{Gap by industry of the issuer of the guaranteed bond (bp)}\label{tab:sector}
\small
\setlength{\tabcolsep}{4pt}
\begin{tabular}{lrcrrcr}
\toprule
& \multicolumn{3}{c}{Construction} & \multicolumn{3}{c}{Other}\\
\cmidrule(lr){2-4}\cmidrule(lr){5-7}
& Gap & 95\% int.\ or (s.e.) & Bonds & Gap & 95\% int.\ or (s.e.) & Bonds\\
\midrule
Matched, corporate bonds, 30 days & 11.8 & [8.0, 18.4] & 52 & 10.5 & [2.4, 14.1] & 24 \\
Matched, corporate bonds, 90 days & 13.3 & [6.5, 22.5] & 66 & 11.3 & [2.8, 19.0] & 27 \\
Regression, corporate bonds & 13.2 & (2.6) & 94 & 5.4 & (2.9) & 42 \\
Regression, debentures of the guarantor & 22.2 & (3.5) & 87 & 22.1 & (4.2) & 40 \\
\bottomrule
\end{tabular}
\begin{minipage}{0.98\linewidth}\vspace{4pt}\footnotesize Matched rows give medians as in Table~\ref{tab:match}. The regressions include size and repayment type and use the effects of Table~\ref{tab:reg}, column (2), or effects for bank, tenor and month. Bonds are guaranteed bonds. Each group is estimated separately with all controls.\end{minipage}
\end{table}

Construction companies issued 94 of the 136 senior guaranteed bonds. Their controls are never construction companies, so a premium for real estate risk could appear as an effect of the guarantee. Table~\ref{tab:sector} separates the two groups.

Against unsecured corporate bonds, the evidence is mixed. The medians of matched pairs are similar, but the regressions give 13.2~bp (2.6) for construction companies and 5.4 (2.9) for other issuers. Estimated jointly, the difference is 7.6~bp (2.3). It falls to 2.9~bp (3.6) in the 14 months in which both groups issued bonds, and it is 1.7~bp (2.8) among the guaranteed bonds alone. The larger numbers thus partly reflect when the two groups issued. The gap to corporate bonds also grew more for construction companies after the central bank tightened its credit controls for real estate in September 2024 \citep{cbc2024}, by 10.1~bp (4.6), but a break one year earlier gives a similar 8.3 (4.7), so we do not attribute this to the policy. We neither conclude nor exclude that the market charges construction companies more.

Against the debentures of the guarantor, the two groups show the same gap, 22.2 (3.5) and 22.1~bp (4.2).

\paragraph{Underwriters.}
The two types of bonds are also sold through different channels. The underwriter belongs to the group of a large state-linked bank for 110 of the 136 guaranteed bonds (Taiwan Cooperative, Mega, Hua Nan, First, Bank of Taiwan, Chang Hwa and Land Bank), but for only 56 of the 742 unsecured bonds, which are mostly sold by Yuanta, Capital, Fubon and KGI. With effects for the underwriter group added to column (2) of Table~\ref{tab:reg}, the gap is 11.1~bp (2.6), so the channel does not explain it. Leaving out one guaranteeing bank at a time gives 9.2 to 11.4~bp.

\section{Size, leverage and profitability of the issuer}\label{sec:issuer}

A guaranteed bond may pay more because investors look at the issuer as well as the bank. We use the log of total assets, the ratio of liabilities to assets and the return on assets (Table~\ref{tab:issuer}). We do not add them to the comparison with bank debentures: they would vary only among the guaranteed bonds, so the estimated gap could hardly change, and a stable gap would not be evidence.

\begin{table}[t]
\centering
\caption{Regressions with controls for the issuer (bp)}\label{tab:issuer}
\small
\setlength{\tabcolsep}{5pt}
\begin{tabular}{lrrrrrr}
\toprule
& & Log & & Return & \multicolumn{2}{c}{Bonds}\\
\cmidrule(l){6-7}
& Guaranteed & assets & Leverage & on assets & Guar. & All\\
\midrule
\multicolumn{7}{l}{\emph{Panel A. Against unsecured corporate bonds}}\\
No issuer controls & 8.3 (2.5) &  &  &  & 136 & 439 \\
Issuer controls & 6.5 (3.9) & $-$0.2 (0.8) & 0.3 (0.6) & $-$0.3 (0.1) & 136 & 439 \\
Same, issuers of overlapping size & 5.8 (7.0) & 0.3 (2.0) & 2.4 (1.5) & 0.0 (0.6) & 50 & 106 \\
\addlinespace
\multicolumn{7}{l}{\emph{Panel B. Guaranteed bonds only}}\\
Coupon, effects for rating &  & $-$0.9 (1.8) & $-$0.1 (1.7) & 0.1 (0.6) & 136 & 136 \\
Coupon, effects for guarantor &  & $-$1.1 (2.3) & $-$0.2 (2.1) & 0.1 (0.5) & 127 & 127 \\
Coupon minus fair yield &  & $-$0.2 (1.9) & 0.7 (1.3) & 0.0 (0.4) & 118 & 118 \\
\bottomrule
\end{tabular}
\begin{minipage}{0.96\linewidth}\vspace{4pt}\footnotesize Leverage is liabilities over assets, in units of 10 percentage points. Return on assets is pre-tax profit over assets, in percentage points. All regressions include issue size, repayment type and tenor. Panel A also has effects for rating and month, and Panel B for rating or guarantor and quarter. The overlap in Panel A is assets of NT\$44 to 328 billion. Standard errors clustered by issuer in parentheses.\end{minipage}
\end{table}

\paragraph{Guaranteed against unsecured bonds.}
In the subsample with accounts the gap is 8.3~bp (2.5) without the controls, less than the 10.3 in the full sample. With them it is 6.5~bp (3.9) and no longer significant at the 5 percent level. In the regression of the difference from the fair yield, the same controls reduce the gap from 8.5~bp (2.7) to 4.4 (3.8). The estimates fall and become less precise, because the two groups hardly overlap in size: for 86 of the 136 guaranteed bonds, the issuer is smaller than every unsecured issuer in the subsample. Where the sizes overlap, 50 guaranteed and 56 unsecured bonds remain, and the gap is 5.8~bp (7.0). The data can thus neither show that the guarantee causes this gap nor that the characteristics of the issuer do. No choice of controls can solve this, because unsecured bonds of such small companies are missing.

\paragraph{Among guaranteed bonds.}
Panel B asks whether guaranteed bonds of larger, less indebted or more profitable issuers pay less. We find no sign of this, whether the regression has effects for the rating or for the guaranteeing bank, or uses the difference from the fair yield. The test has limits: the standard errors allow an effect of about 3~bp for 10 percentage points of leverage and of a few basis points for a doubling of assets.

If accounts are used only once they are published, with those of the year before last for issues in the first quarter, the results are practically the same.

\section{Guaranteed subordinated bonds}\label{sec:sub}

We keep the 26 guaranteed subordinated bonds apart because their claim on the issuer is junior. This concerns the issuer, not necessarily the claim on the bank. For one of these bonds, Fitch states that the guarantee is a senior obligation of the bank and assigns the rating of the bank \citep{fitch2026}. If the guarantee alone determined the price, such bonds would pay about the same as other bonds with the guarantor's rating. They pay far more: we match them with unsecured corporate bonds that have the rating of the guarantor, not lowered for subordination (tenor within one year, issue date within 180 days). The median gap is 165~bp for the 13 bonds with a match. If the rating is lowered by one notch, as in the TPEx rule, it is 164~bp for 12 bonds. The nine with a fair yield at issuance, which already reflects the lower notch, are a median of 104.3~bp above it (Table~\ref{tab:fair}). Investors thus do not look only at the guarantor. We cannot say why the difference is so large, because we have not read the contracts. Leaving these bonds out makes our main estimates smaller, not larger.

\section{Interpretation}\label{sec:interpretation}
If the guarantee covers principal and interest in full and is paid on time, a holder loses only if both the issuer and the bank fail to pay. On credit risk alone, such a bond should then pay no more than the bank's own senior debt. Section~\ref{sec:bank} shows the opposite. Part of this gap is common to corporate bonds. Whether the rest is a puzzle depends on the terms of the guarantee and on how investors see the issuer.

\paragraph{Terms of the guarantee.}
We searched for these terms in public documents of nine issues: seven senior issues of five companies and two subordinated ones. We read the sale announcements or, for three issues, the prospectus. All of them say that a named bank guarantees the bond under a separate guarantee contract. None states whether interest is covered or whether the bank waives the right to require action against the issuer first. The full terms are thus not in the documents that we read.

Indirect evidence points to broad guarantees. For bank-guaranteed convertible bonds, the self-regulatory rules of the securities association, in the 2011 version that we read, require that the guarantee covers interest as well as principal and that the bank waives this right or pays immediately and in full \citep{twsa2011}. These rules do not cover straight bonds. A study of recovery rates notes that holders of guaranteed corporate bonds in Taiwan, mostly funds at the time, usually required the waiver \citep{shen2006}. The issuance file names interest or accessory debts for 57 of the 136 senior bonds. This is weak evidence, because the absence of the word does not mean that interest is not covered. Bonds that name interest do not pay less, as one would expect if incomplete coverage caused the gap. Relative to corporate bonds they even pay 6.0~bp (2.2) more. A better guarantee should not raise the coupon, and the difference seems to reflect which bonds use the wording: 82 percent of them are from construction companies, against 59 percent of the others, and 23 of the 57 were issued in 2026, against 8 of 79. With effects for construction companies and for guaranteed bonds issued in 2026 it falls to 3.1~bp (2.0), and among guaranteed bonds alone it is 0.1 (3.0). We draw no conclusion about coverage from this field. We have also not verified that a claim under the guarantee and a senior debenture rank equally if the bank fails.

\paragraph{Possible explanations.}
Our data allow a partial assessment of the possible explanations:
\begin{itemize}
\item \emph{Credit differences between guarantors with the same rating.} This cannot explain the gap to the guarantor's own debentures, which holds the bank fixed.
\item \emph{Corporate bonds against bank bonds.} Unsecured corporate bonds also pay more than debentures of the same rating. This accounts for a third to a half of the gap to debentures, but not for the gap to unsecured corporate bonds or to the fair yield.
\item \emph{Issue size.} Size does not account for the gap: it remains with size controls, among smaller bonds, and in matches of similar size within 90 days. Size is an imperfect measure of liquidity, however, and trades of guaranteed bonds are rare in our data.
\item \emph{Issuer credit.} Investors may price the unrated issuer directly, for example because a call on the guarantee involves delay or legal cost. The high coupons of guaranteed subordinated bonds are consistent with this. The annual accounts leave the question open. Among guaranteed bonds, size, leverage and profitability are not clearly priced. Compared with unsecured bonds, however, they may explain part of the gap (Table~\ref{tab:issuer}). Bonds of the same issuer, issued on different dates, also show no clear common deviation from the fair yield. With effects for curve and quarter and controls for tenor, size and repayment type, the correlation is 0.02 in 150 pairs; with year instead of quarter effects it is 0.14. Random assignment gives values between $-$0.15 and 0.16 in 95 percent of cases. These tests have limited power, and other aspects of issuer credit, such as interest coverage, are not in our data.
\item \emph{Industry.} Real estate risk may add to the gap to corporate bonds, but the evidence is mixed. It does not explain the gap to the guarantor's debentures, which is the same for other issuers (Table~\ref{tab:sector}).
\item \emph{Investor base.} Some investors may avoid unfamiliar issuers, or may face limits on exposure to the guaranteeing bank. The legal limits for insurers do not seem strict enough to explain the gap (Section~\ref{sec:bank}). We do not observe holders.
\end{itemize}

The investor base may also explain why guaranteed bonds no longer look expensive, as they did in the early 2000s \citep{pan2004,liang2006}. Many of the bond funds that were then seen as a main source of demand later became money market funds. The conversion was completed at the end of 2010, and these funds may hold only instruments with a remaining maturity of at most one year \citep{sitca}. They can no longer buy a five-year guaranteed bond when it is issued. This fits the change in sign, but the samples, benchmarks and methods differ, and we cannot test it with our data.

The issuer also pays the bank a guarantee fee, which is not in our data. Its total cost relative to an unsecured issuer with the same rating is therefore larger than the gap we report. This does not mean that a guarantee is a poor choice for the issuer: the relevant alternative is the rate that it would pay without one, which we do not observe.

\section{Implications for policy and practice}\label{sec:policy}

\paragraph{Official valuation.}
The curve of the guarantor's rating gives a yield below the one at which guaranteed bonds are issued. For the official price, the relevant number is the full deviation, not the difference from unsecured bonds. For a five-year bond issued at par with a coupon of 1.96 percent, the median coupon of the senior guaranteed bonds, the median deviation of 23.4~bp means an official price about 1.1 percent above the issue price. Larger issues deviate less. If we add up the deviations of the 118 bonds with a fair yield, the official prices at issuance exceed the issue prices by about NT\$0.8 billion in total, or 0.7 percent of the NT\$109 billion issued. This is small for the market as a whole, but it is systematic and concerns an entire class of bonds.

The Taipei Exchange could introduce an add-on for guaranteed bonds, or a separate curve. Our test suggests that even a fixed add-on would have reduced the errors at issuance in 2025 and 2026. The deviation is not stable in every year, however, so an add-on should be reviewed regularly and be based on enough recent issues. The case for a correction does not depend on the cause of the deviation. Its best form does, for example whether it should vary with the size of the issuer. The exchange could also publish how its fair yields compare with new issues by type of bond. Whether official prices are too high later in the life of a bond is not established, because there are too few trades.

\paragraph{Insurers and funds.}
Institutions that value new guaranteed bonds with the official prices may record a value above the issue price. The effect is small, but it has the same sign for most of these bonds, so it does not average out across holdings. It matters for bonds carried at fair value, not for those held at amortized cost. Risk managers who group bonds by rating could treat guaranteed bonds as a separate class.

\paragraph{Banks and construction companies.}
Construction companies account for NT\$81 billion of the NT\$123 billion outstanding. A guarantee is a form of credit under the Banking Act \citep[Article 5-2]{bankingact}, so the banks carry the risk of these issuers although investors hold the bonds. Publishing the amounts guaranteed for construction companies would make this exposure visible.

\paragraph{Open data.}
The open issuance files could report guarantee and seniority in separate fields. The exchange already makes the distinction in its valuation rules. Using the seniority coding of the open files unchanged would have raised our regression estimate from 10 to 39~bp.

\section{Limitations}
\begin{enumerate}
\item \emph{Ratings.} The main tables use ratings of December 2026. Ratings at issuance are available only for bonds with a fair yield since 2022; they give similar results (Table~\ref{tab:fair}).
\item \emph{Fair yields.} The fair yield is a model value from the quotes of securities firms, not a traded price. Thirteen senior guaranteed bonds issued since 2022 are missing from that comparison (Section~\ref{sec:data}).
\item \emph{Industry.} No unsecured bond in the sample is issued by a construction company, so the premium for this industry cannot be estimated separately from the guarantee. The 42 guaranteed bonds of other issuers give less precise estimates.
\item \emph{Issuer accounts.} Accounts are available for 303 of the 742 unsecured bonds, and few unsecured issuers are as small as those of guaranteed bonds. The gap to unsecured corporate bonds therefore cannot be separated from issuer size. We do not have interest coverage.
\item \emph{Seniority and contracts.} For guaranteed bonds, seniority is taken from the title of the issue. A title need not mention subordination: three tranches of one financial holding company are coded as subordinated although the title of the issue does not say so. We did not find the guarantee contracts in public documents and have not read them.
\item \emph{Survivorship.} Only bonds outstanding in December 2026 are included. Short bonds from earlier years have matured, and no guaranteed bond in the sample was issued before 2021.
\item \emph{Coupon and pricing date.} We treat the coupon as the issue yield, which assumes issuance at par. Issue prices are not in the data. Coupons are fixed some days before the issue date.
\item \emph{Amortization.} Some bonds repay principal in installments, so their average life is shorter than their tenor.
\item \emph{Exploratory analysis.} The analysis was not specified in advance, and we do not correct for multiple testing. The results should be confirmed on new issues.
\end{enumerate}

\section{Conclusion}
The Taipei Exchange values bonds that take their rating from a guaranteeing bank with the curve of that rating. At issuance this works for unsecured corporate bonds but not for senior guaranteed bonds, whose coupons are a median of 23.4~bp above the official fair yield, or 12.1~bp more than those of unsecured bonds with controls. A fixed add-on estimated from 2022 to 2024 would have reduced the mean absolute error by more than half in 2025 and 2026, although the deviation is not stable in every year.

Direct comparisons between bonds agree. Guaranteed bonds pay a median of 11.3~bp more than matched unsecured corporate bonds and about 20~bp more than the senior debentures of the same bank. A third to a half of the second gap is also found in unsecured corporate bonds. Neither outdated ratings nor the underwriter explain the gap to unsecured corporate bonds. The characteristics of the issuers may: most are construction companies and much smaller than unsecured issuers, and with controls for size, leverage and profitability the gaps are no longer significant. The terms of the guarantee, liquidity and the investor base also remain possible.

For valuation, the size of the deviation matters even if its cause is open. For the question of what a bank guarantee is worth to investors, our data give no final answer. Two additions would help most: the guarantee contracts and more transaction prices.

\section*{Data and code}
The issuance data are published by the Taipei Exchange through \url{https://data.gov.tw} (data sets 11405 and 11404) under the Open Government Data License, version 1.0. These data, the seniority checks and the code for all tables and figures are available at \url{https://github.com/Siemingfong/twd-bond-issue-spreads}. The other inputs of Tables~\ref{tab:fair}, \ref{tab:oos} and~\ref{tab:issuer} are not included. Daily fair prices and trades are published on the website of the Taipei Exchange (\url{https://www.tpex.org.tw}) and are not redistributed. The same holds for the annual accounts from the Market Observation Post System (\url{https://mops.twse.com.tw}).

\section*{Funding and conflicts of interest}
This research received no funding. The author has no conflicts of interest to declare.

\section*{Use of AI tools}
An AI assistant (Claude, Anthropic) was used to write code, run the analysis, search the literature and draft the text. The author is responsible for the content.

\end{document}